\documentclass[11pt]{article}
\usepackage[margin=1in]{geometry}
\usepackage[T1]{fontenc}
\usepackage{lmodern,xcolor}
\usepackage[normalem]{ulem}
\usepackage{amsmath,amssymb,graphicx}
\usepackage[hidelinks]{hyperref}
\usepackage[authoryear,round]{natbib}
\usepackage[hidelinks]{hyperref}
\graphicspath{{plots/}}

\newcommand{\ind}{\mathbf 1}
\newcommand{\figurefile}[1]{\includegraphics[width=.84\linewidth]{#1}}
\title{Distance-Profile Tests for Functional Data}
\author{Tianhang (Chris) Wang}
\date{}
\begin{document}
\maketitle

\begin{abstract}
We consider the nonparametric two-sample problem of testing whether two samples of functional data come from the same distribution. 
Existing methods often focus on specific distributional characteristics, 
such as mean and covariance functions, but differences between two populations may not be reflected in these characteristics. 
We investigate the use of distance profiles for functional two-sample testing and 
consider twelve variants of the original distance-profile test by varying the choice of reference samples, 
the way profile differences are summarized, and whether these differences are standardized. 
Through simulation studies, we compare these tests with existing methods under a range of alternatives involving differences in mean functions, 
covariance structures, and principal component score distributions. 
The results show that distance-profile tests are particularly effective in detecting differences in tail behavior and modality, 
including settings in which the two populations have identical mean and covariance functions. 
Their relative performance, however, varies across different types of distributional differences. 
These findings illustrate the value of distance-profile methods for comparing functional data beyond conventional moment-based comparisons.
\end{abstract}

\section{Introduction}

Functional data arise when each observation is a curve. Examples include daily activity recorded by wearable accelerometers, 
electroencephalogram (EEG) signals, and physiological measurements collected over time\cite{goldsmith2015,wang2016}. 
In many studies, the aim is to compare curves from two populations. For example, a study of daily activity  
might ask whether groups differ in when they are active. The mean function describes the average curve, 
and the covariance function describes how measurements at different times vary together. Two groups can either be different in   
mean or covariance, or agree on both summaries and still differ in other broader characters like skewness, tail heaviness and bimodality.  

Let $X_1,\ldots,X_m \overset{\mathrm{iid}}{\sim} P$ and $Y_1,\ldots,Y_n \overset{\mathrm{iid}}{\sim} Q$ be two independent samples
of random curves defined on a common interval, which we take to be $[0,1]$. We consider the two-sample problem
\[
  H_0: P=Q
  \qquad \text{versus} \qquad
  H_1: P\ne Q.
\]
Here $P$ and $Q$ are the distributions of the entire curves. We seek a test of this hypothesis without specifying a parametric model for
either distribution.  

One way to compare $P$ and $Q$ is to consider the specific characteristics of the two distributions. When the corresponding moments exist, equality of 
distributions implies the equality of mean and covariance functions. However, the inverse is not necessarily true. Many existing tests for functional data 
focus on these two characters, even though the equality in mean and covariance functions does not always suggest the equivalence of $P$ and $Q$. 

When the corresponding moments exist, let $\mu_p(t)$ and $\mu_Q(t)$ denote the mean functions of the two distributions, and let $C_P(s, t)$ and $C_Q(s, t)$ 
denote the covariance functions. Functional mean tests consider whether $\mu_P(t) = \mu_Q(t)$ for all $t \in[0, 1]$. \citet{zhang2014} proposed a test based 
on the integral of a point-wise F-statistic over the domain, while \citet{zhang2019} proposed using the maximum of the point-wise F-statistic. Both methods 
assume that the populations share a common covariance function. In contrast, \citet{zhang2010} created a test based on $L^2$-norm distances for comparing the 
mean functions of two Gaussian distributions with possibly different covariance functions.

However, differences in $P$ and $Q$ need not be reflected in their mean or covariance functions. Two populations may agree on both operators but still differ
in other distributional characteristics. \citet{gretton2012} developed a kernel-based two sample test using the maximum mean discrepancy (MMD), which 
compares the kernel mean embeddings of two distributions. \citet{dette2024} created a two sample test within Hilbert space based on the differences between
characteristic functions, without requiring moment conditions. 

\citet{pomann2016} proposed the functional Anderson-Darling (FAD) test, which uses functional principal component analysis (FPCA) to derive common directions 
of variations, and applies univariate Anderson--Darling tests to compare the distributions of FPCA scores along these directions. 

Distance-based methods provide a general approach to comparing two samples and are not limited to functional data. These methods can be applied to numerous 
types of data whenever a suitable metric is available. If the groups have the same distribution, their distances
from a fixed reference object have the same distribution. 
If one group tends to lie closer to that reference, the two groups can differ in the proportion of observations lying within a given radius. 
This idea only requires a metric to define the distances between objects. It can be used with curves, shapes, or covariance matrices. 
For example, \citet{zhang2022shape} used an energy test to compare shapes, and \citet{pigoli2014} 
developed a permutation test based on Hilbert--Schmidt distances to compare covariance functions. 

\citet{dubey2024} introduced the concept of a distance profile.
For a fixed reference object $z$, a metric $d$ and a radius $u$, the distance profiles under $P$ and $Q$ are defined as
\[
F_z^X(u)=P\{d(X,z)\leq u\}, \qquad
F_z^Y(u)=Q\{d(Y,z)\leq u\}, \quad u\geq 0.
\]
Under $H_0:P=Q$, these two profiles are identical for every
reference function $z$. The distance-profile test measures
the discrepancy between the empirical profiles by integrating
their squared differences over a series of $u$ and aggregating over
the reference objects in both samples.

We compare distance-profile tests with alternatives based on means,
covariances, and characteristics in distributions. The simulations vary the features
that differ between the two groups so that we can examine which
differences each test detects. Section~\ref{sec:methods} describes the tests and how they are calibrated. 
Sections~\ref{sec:sim-study} and~\ref{sec:sim-results} present the data generation and results, including separate comparisons for changes in mean and covariance. 
Section~\ref{sec:discussion} discusses the findings and directions for further work.

\section{Methods}\label{sec:methods}

\subsection{Samples and distances}

Let $X_1,\ldots,X_{m} \overset{\mathrm{iid}}{\sim} \, P$ and $Y_1,\ldots,Y_{n} \overset{\mathrm{iid}}{\sim} \,\, Q$ be random functions in $L^2[0,1]$. 
The standard $L^2$ distance between these two curves can be denoted as: 
\[
 d_{L^2}(f,g)=\left\{\int_0^1[f(t)-g(t)]^2\,dt\right\}^{1/2}, 
\]
and the standard $L_1$ distance can be defined as: 
\[
d_{L^1}(f, g) = \int_0^1 |f(t) - g(t)| \, dt. 
\]


\subsection{Distance-profile tests}

\subsubsection{Profiles and their empirical estimates}

For a reference curve $z$ and radius $u\ge 0$, we define a ball
$B(z,u)=\{w:d(z,w)\le u\}$ containing the curves that are within
distance $u$ of $z$. The population distance profiles are
\[
 F_z^X(u)=P\{X\in B(z,u)\},\qquad
 F_z^Y(u)=Q\{Y\in B(z,u)\},
\]
where $d$ denotes the distance. The two profiles are cumulative distribution functions of distances
from the same reference $u$. If $P=Q$, they should agree for all $z$ and $u$. 
Otherwise, their difference at a particular $(z,u)$ is the difference in the empirical probability of observations in each distribution  falling within the ball $B(z, u)$.  
Essentially, the distance profile statistic can map the corresponding distances between each observation, which is usually high dimensional, 
to a one dimensional probability distribution, and therefore, properties in probability can be applied. 

We use the observed curves as references. For reference $X_i$, the
empirical profiles are as follows: 
\begin{align*}
 \widehat F_{X_i}^X(u)
 &=\frac{1}{n_X-1}\sum_{\ell\ne i}\ind\{d(X_i,X_\ell)\le u\},&
 \widehat F_{X_i}^Y(u)
 &=\frac{1}{n_Y}\sum_{j=1}^{n_Y}\ind\{d(X_i,Y_j)\le u\}.
\end{align*}
For reference $Y_j$, they are
\begin{align*}
 \widehat F_{Y_j}^X(u)
 &=\frac{1}{n_X}\sum_{i=1}^{n_X}\ind\{d(Y_j,X_i)\le u\},&
 \widehat F_{Y_j}^Y(u)
 &=\frac{1}{n_Y-1}\sum_{\ell\ne j}\ind\{d(Y_j,Y_\ell)\le u\}.
\end{align*}
Omitting the reference from its own group removes the contribution
of its automatic zero distance. Cross-group profiles use all curves
in the other group. Write
$\widehat\Delta_z(u)=\widehat F_z^X(u)-\widehat F_z^Y(u)$.

\subsubsection{Original distance-profile statistic}

The unweighted statistic of Dubey, Chen, and M\"uller \cite{dubey2024} first integrates the squared difference at each
reference. It then averages within each reference group and adds
the two averages:
\begin{align}
 T_X &=\frac{1}{n_X}\sum_{i=1}^{n_X}
              \int_0^\infty\widehat\Delta_{X_i}(u)^2\,du,\qquad
 T_Y =\frac{1}{n_Y}\sum_{j=1}^{n_Y}
              \int_0^\infty\widehat\Delta_{Y_j}(u)^2\,du,
 \label{eq:dp-components}\\
 T_{\mathrm{DP}}&=\frac{n_Xn_Y}{N}(T_X+T_Y).
 \label{eq:original-dp}
\end{align}
Each group contributes one average even when the sample sizes
differ. At the population level, the quantity underlying
$T_X+T_Y$ is
\[
 \int_{\mathcal H}\int_0^\infty
       \{F_z^X(u)-F_z^Y(u)\}^2\,du\,d(P+Q)(z),
 \qquad \mathcal H=L^2[0,1].
\]
This quantity is zero under $P=Q$. It is positive when the profiles
differ over a set of references and radii with positive measure.
The use of squares lets discrepancies from different references or
radii contribute even when their signs differ.

\subsubsection{Standardization and the twelve variants}

For a fixed reference, each profile is a sample proportion. Let
$N_g(z)$ be the number of observations used in its profile for
group $g$. Thus $N_g(z)=n_g-1$ if $z$ is an observation from
group $g$, and $N_g(z)=n_g$ otherwise. Conditional on the
reference, the remaining observations from each group are
independent. We estimate the pointwise variance of the
profile difference by
\begin{equation}\label{eq:dp-var}
 \widehat V_z(u)=
 \frac{\widehat F_z^X(u)\{1-\widehat F_z^X(u)\}}{N_X(z)}
 +\frac{\widehat F_z^Y(u)\{1-\widehat F_z^Y(u)\}}{N_Y(z)}.
\end{equation}
This is a variance estimate for the difference at reference $z$
and radius $u$. Profiles at different radii share observations, and
the final statistics are calibrated by permutation.

Define the unstandardized and standardized contrasts by

\[
 A_{z,0}(u)=\widehat\Delta_z(u),\qquad
 A_{z,1}(u)=\frac{\widehat\Delta_z(u)}
                  {\sqrt{\widehat V_z(u)+\varepsilon}}.
\]
The constant $\varepsilon>0$ keeps the denominator positive,

including at radii where both empirical proportions are zero
or one. For a given profile difference, standardization increases
its contribution relative to an equally large difference with
higher estimated variance.

Let $G\in\{X,Y\}$ denote the reference group, and let
$G_1,\ldots,G_{n_G}$ be its curves. Let
$u_1,\ldots,u_J$ be an equally spaced grid from zero to
$\max_{a,b}D_{ab}$, with spacing $\delta_u$. The code defaults are $J=300$ and
$\varepsilon=10^{-8}$. The statistics used in
the simulations have the form
\begin{align}
 T^{\mathrm{int}}_{G,q,s}
 &=\frac{\delta_u}{n_G}\sum_{i=1}^{n_G}\sum_{j=1}^J
         |A_{G_i,s}(u_j)|^q,\qquad q\in\{1,2\},\quad s\in\{0,1\},
 \label{eq:dp-integrated}\\
 T^{\max}_{G,s}
 &=\frac{1}{n_G}\sum_{i=1}^{n_G}\max_{1\le j\le J}
         |A_{G_i,s}(u_j)|,\qquad s\in\{0,1\}.
 \label{eq:dp-maximum}
\end{align}
The maximum is taken over radii separately for each reference.
The resulting maxima are then averaged over the reference group.
The numerical version of the original DP statistic also uses
the equally weighted radius sum in~\eqref{eq:dp-integrated}.
In this notation, it is $(n_Xn_Y/N)
(T^{\mathrm{int}}_{X,2,0}+T^{\mathrm{int}}_{Y,2,0})$.

Table~\ref{tab:dp-variants} gives the names used in the figures.
The absolute-value statistic increases linearly with the size of
a profile difference. Squaring gives larger differences more
weight relative to smaller ones. The maximum statistic records
the strongest discrepancy for each reference. Using one reference
group at a time also lets us examine whether the same alternatives
are easier to detect around curves from one group.

\begin{table}[htbp]
\centering\small
\begin{tabular}{lll}
\hline
Summary at each reference & Unstandardized & Standardized \\
\hline
Integrated absolute difference &
\texttt{abs\_X}, \texttt{abs\_Y} &
\texttt{abs\_X\_std}, \texttt{abs\_Y\_std} \\
Integrated squared difference &
\texttt{squared\_X}, \texttt{squared\_Y} &
\texttt{squared\_X\_std}, \texttt{squared\_Y\_std} \\
Maximum absolute difference &
\texttt{sup\_X}, \texttt{sup\_Y} &
\texttt{sup\_X\_std}, \texttt{sup\_Y\_std} \\
\hline
\end{tabular}
\caption{The twelve distance-profile variants. The suffix \texttt{X} or
\texttt{Y} identifies the reference group.}
\label{tab:dp-variants}
\end{table}

\subsection{Mean and covariance comparators}

\subsubsection{Functional mean tests}

Let $\bar X_r$ and $\bar Y_r$ be the sample means at $t_r$ and
let $s_{X,r}^2$ and $s_{Y,r}^2$ be the corresponding sample
variances. Set
\[
 D_r^{\mathrm{mean}}=\bar X_r-\bar Y_r,\qquad
 U_r=\frac{(D_r^{\mathrm{mean}})^2}{s_{X,r}^2/n_X+s_{Y,r}^2/n_Y}.
\]
The denominator in $U_r$ estimates the pointwise variance of
the mean difference using separate group variances, as in Welch's
statistic \cite{welch1947}. The three statistics are
\begin{align*}
 T_{\mathrm{mean}}&=\sum_{r=1}^m w_r(D_r^{\mathrm{mean}})^2,&
 T_{\mathrm{int}}&=\sum_{r=1}^m w_rU_r,&
 T_{\max}&=\max_{1\le r\le m}U_r.
\end{align*}
The first measures overall separation between the sample mean
curves on the original measurement scale. The second gives more weight to
times at which the estimated mean difference is more precise.
The third can respond to a mean difference concentrated over
a short part of the domain. Integrating or maximizing a
pointwise statistic is related to functional ANOVA tests
\cite{zhang2014,zhang2019}. Here all three statistics use the
same label permutations within each dataset. They appear as
\texttt{functional\_t\_unstd}, \texttt{functional\_t\_std\_int},
and \texttt{functional\_t\_std\_sup} in the figures.

The fourth mean comparator, labeled \texttt{l2\_norm\_mean},
uses the same integrated squared mean difference with the
scaled chi-square calibration of Zhang, Liang, and Xiao
\cite{zhang2010}. Let $\widehat C_X$ and $\widehat C_Y$ be the
sample covariance functions and define
\[
 \widehat\Gamma(s,t)=N\left\{\frac{\widehat C_X(s,t)}{n_X}
                              +\frac{\widehat C_Y(s,t)}{n_Y}\right\}.
\]
This estimates the covariance of
$\sqrt N\{\bar X-\bar Y\}$. In the Gaussian formulation of
\cite{zhang2010}, the null law of the squared norm is a
weighted sum of independent chi-square variables. We match
its first two cumulants using the grid estimates
\[
 S_1=\sum_{r=1}^m w_r\widehat\Gamma(t_r,t_r),\qquad
 S_2=\sum_{r=1}^m\sum_{s=1}^m
          w_rw_s\widehat\Gamma(t_r,t_s)^2.
\]
The reference distribution for $NT_{\mathrm{mean}}$ is
$\widehat\beta\chi^2_{\widehat\nu}$, where
$\widehat\beta=S_2/S_1$ and $\widehat\nu=S_1^2/S_2$.
We obtain the $p$-value from its upper tail. On the common
grid, this test and the unstandardized permutation mean
test use the same discrepancy up to the factor $N$.

\subsubsection{Hilbert--Schmidt covariance test}

Following Pigoli et al.\ \cite{pigoli2014}, we compare the two
sample covariance functions by the squared Hilbert--Schmidt
distance between their operators. For example,
\[
 \widehat C_X(s,t)=\frac{1}{n_X-1}\sum_{i=1}^{n_X}
 (X_i(s)-\bar X(s))(X_i(t)-\bar X(t)),
\]
and $\widehat C_Y$ is defined in the same way. The grid statistic is
\[
 T_{\mathrm{HS}}=
 \sum_{r=1}^m\sum_{s=1}^m w_rw_s
 \{\widehat C_X(t_r,t_s)-\widehat C_Y(t_r,t_s)\}^2.
\]
The diagonal terms reflect differences in variance at individual
times. The off-diagonal terms reflect changes in how values at
different times vary together. Each permutation recomputes the
means and covariance functions in the two permuted groups. The
figure label is \texttt{dist\_hs}.

\subsection{Distribution comparators}

\subsubsection{Gaussian maximum mean discrepancy}

Let $k$ be a kernel with reproducing kernel Hilbert space
$\mathcal H_k$. MMD compares the expected feature maps
$m_P=\mathbb E_{X\sim P}[k(X,\cdot)]$ and
$m_Q=\mathbb E_{Y\sim Q}[k(Y,\cdot)]$ through
$\operatorname{MMD}^2(P,Q)=\|m_P-m_Q\|_{\mathcal H_k}^2$
\cite{gretton2012}. With a characteristic kernel, equality of
these embeddings characterizes equality of distributions.
We use the Gaussian kernel on the observed curves,
\[
 k(f,g)=\exp\left\{-\frac{d_m(f,g)^2}{2\widehat\sigma^2}\right\},
 \qquad \widehat\sigma=\operatorname{median}\{D_{ab}:a<b\}.
\]
The estimator used in the comparison is
\begin{align}
 T_{\mathrm{MMD}}={}&
 \frac{\sum_{i\ne i'}k(X_i,X_{i'})}{n_X(n_X-1)}
 +\frac{\sum_{j\ne j'}k(Y_j,Y_{j'})}{n_Y(n_Y-1)}
 -\frac{2\sum_{i,j}k(X_i,Y_j)}{n_Xn_Y}.
 \label{eq:mmd}
\end{align}
The two within-group averages exclude self-pairs. This is the
U-statistic form of squared MMD for a fixed kernel. We estimate
the bandwidth from the pooled distances, so it has the same
value for every relabeling. The permutation test uses the signed
statistic in~\eqref{eq:mmd}, including any negative values.

\subsubsection{Anderson--Darling on pooled FPCA scores}

We estimate a common set of functional principal components from
the pooled curves. Let $\bar Z$ and $\widehat C$ be the pooled
sample mean and the $m$-by-$m$ sample covariance matrix on the
grid, and let $W=\operatorname{diag}(w_1,\ldots,w_m)$.
We take the leading $L$ eigenvectors $v_\ell$ of
$W^{1/2}\widehat C W^{1/2}$ and set
$\widehat\phi_\ell=W^{-1/2}v_\ell$. Curve $Z_a$ has score
\[
 \widehat\xi_{a\ell}
   =\sum_{r=1}^m w_r\{Z_a(t_r)-\bar Z(t_r)\}
                      \widehat\phi_\ell(t_r).
\]
This step places both groups on the same estimated axes.

For component $\ell$, let $\widehat F_\ell$ and
$\widehat G_\ell$ be the empirical score distribution functions
from the two groups, and let
$\widehat H_\ell=(n_X\widehat F_\ell+n_Y\widehat G_\ell)/N$.
At the ordered distinct pooled scores $z_{\ell 1}<\cdots<z_{\ell M_\ell}$,
write $\Delta\widehat H_\ell(z)$ for the empirical jump at $z$.
The two-sample Anderson--Darling statistic \cite{pettitt1976}
takes the form
\[
 A_\ell^2=\frac{n_Xn_Y}{N}
 \sum_{h=1}^{M_\ell-1}
 \frac{\{\widehat F_\ell(z_{\ell h})-\widehat G_\ell(z_{\ell h})\}^2}
      {\widehat H_\ell(z_{\ell h})\{1-\widehat H_\ell(z_{\ell h})\}}
 \Delta\widehat H_\ell(z_{\ell h}).
\]
The last score is omitted because the pooled CDF is one there.
The inverse CDF variance factor gives more weight to discrepancies
in the tails of the projected scores. We keep the pooled basis
fixed, permute the labels of the scores, and compute a $p$-value
$p_\ell$ for each component. The overall $p$-value is
$\min\{1,L\min_\ell p_\ell\}$. This comparator, labeled \texttt{fad},
can detect a difference in any retained marginal projection.
Its sensitivity therefore depends on the directions retained by
pooled FPCA.

\subsubsection{Energy distance based on characteristic functionals}

For $f,h\in L^2[0,1]$, write $\langle f,h\rangle$ for the
$L^2$ inner product and
$\varphi_P(h)=\mathbb E_{X\sim P}\{\exp(i\langle X,h\rangle)\}$
for the characteristic functional of $P$. Following Dette and Tang
\cite{dette2024}, we compare the empirical characteristic
functionals by integrating their squared difference against a
reference distribution $\nu$. We take $\nu$ to be centered
Gaussian with covariance operator $\mathcal C_0$ given by the
kernel $C_0(s,t)=\min(s,t)$. The resulting pairwise kernel is
\[
 k_0(f,g)=\exp\{-\langle f-g,\mathcal C_0(f-g)\rangle/2\}.
\]
The quadratic form in the exponent is computed by double
trapezoidal integration. The empirical statistic is
\[
 T_{\mathrm{energy}}=
 \frac{\sum_{i,i'}k_0(X_i,X_{i'})}{n_X^2}
 +\frac{\sum_{j,j'}k_0(Y_j,Y_{j'})}{n_Y^2}
 -\frac{2\sum_{i,j}k_0(X_i,Y_j)}{n_Xn_Y}.
\]
This is the empirical energy distance in \cite[Section 4.2]{dette2024}
for the selected reference distribution. The within-group terms
include self-pairs. Since the kernel is bounded, the comparison
can be made in the infinite-variance scenario as well. In the
figures it is labeled \texttt{new\_energy\_dist}.

\subsection{Permutation calibration}

For each permutation test, we shuffle the labels of the pooled
curves while keeping $n_X$ and $n_Y$ fixed. If $T_{\mathrm{obs}}$
is the observed statistic and $T^{(1)},\ldots,T^{(B)}$ are the
values after relabeling, the upper-tail Monte Carlo $p$-value is
\[
 \widehat p=\frac{1+\sum_{b=1}^B\ind\{T^{(b)}\ge T_{\mathrm{obs}}\}}{B+1}.
\]
The distance matrix, radius grid, kernel matrices, and pooled
FPCA basis depend only on the pooled curves and are unchanged
by a relabeling. Group means, covariances, and the allocation
of observations to within- and between-group comparisons are
updated. For DP, we recalculate the profiles, the reference
group averages, and the pointwise variance estimates. The twelve
DP variants share a set of permutations within each dataset.
FPCA--AD applies the same tail calculation component by component
before Bonferroni adjustment.

Under $P=Q$, the independent curves are exchangeable and the
permutation calibrations apply. Equality of only the means or
only the covariances can also hold under $P\ne Q$. In those
settings, we describe the observed behavior of the moment-based
comparators by their empirical rejection rates.

\section{Simulation Study}\label{sec:sim-study}

\subsection{Data generation}

We generate independent curves on $[0,1]$ from a truncated
Karhunen--Loève expansion,
\[
X_i(t)=\mu(t)+\sum_{k=1}^{K}\xi_{ik}\phi_k(t),
\qquad \xi_{ik}\sim N(0,\lambda_k),
\]
with independent baseline scores and an orthonormal Fourier basis.
We generate the second group by modifying one part of this model.
In figures labeled \emph{With noise}, the tests use the noisy curves
on the observation grid.

\paragraph{Score distributions.}
The two groups share the mean and basis in all score scenarios. The
main comparisons modify selected score distributions while preserving
zero means, variances $\lambda_k$, and independence between scores.
For heavy tails, the selected scores are
$\sqrt{\lambda_k(\nu-2)/\nu}\,T_\nu$, where $T_\nu$ follows a Student
$t$ distribution and $\nu>2$. For skewness, we center and rescale a
skew-normal variable to the baseline variance. For bimodality, we use
$\sqrt{\lambda_k}$ times an equally weighted mixture of $N(-a,1-a^2)$
and $N(a,1-a^2)$, with $1/\sqrt{2}<a<1$. These changes preserve the
mean and covariance functions of the latent curves. Adding independent
noise from the same distribution to both groups preserves these
equalities when the noise has finite second moments.

For the variance comparison, we multiply selected Gaussian score
variances by a common ratio. For the dependence comparison, we introduce
correlation between Gaussian scores and preserve their marginal
distributions. This changes the covariance function of the curves.
For infinite variance, we use scaled Student $t$ scores with an
existing mean and no finite variance. We match their interquartile
ranges to those of the baseline scores.

\paragraph{Mean and component changes.}
For mean shifts, we add $c(\sum_k\lambda_k)^{1/2}g(t)$ to the second
group's mean and keep the score distribution and basis fixed. The
plotted directions are a constant shift, a nonconstant global shift,
and a shift along the first component. In the rotation scenario,
we rotate the first two basis functions in the second group and keep
the baseline score distribution. This changes the covariance directions
while preserving the eigenvalues and total integrated variance.

\subsection{Comparisons and reporting}

Distance-profile tests, the three permutation mean tests, and Gaussian
MMD appear in all plotted alternatives. The mean-shift comparisons
also include the scaled chi-square $L^2$ test. The score comparisons
include FPCA--AD and the energy test, and the finite-variance score
comparisons also include the Hilbert--Schmidt test. We report the
fraction of replicates with $p\le .05$. Under identical distributions,
this estimates the null rejection rate. Numerical results in the text
are approximate readings from the plots.

\section{Simulation Results}\label{sec:sim-results}

\subsection{Identical-distribution baselines}

We first draw both samples independently from the same model,
\[
 \mu_Y=\mu,\qquad \psi_k=\phi_k,\qquad
 \boldsymbol\eta_j\sim N_K(0,\Lambda),\qquad
 \Lambda=\operatorname{diag}(\lambda_1,\ldots,\lambda_K).
\]
Here $P=Q$, so a level-$.05$ test should reject in about
$5\%$ of repeated simulations. We check this separately
for the three simulation families.

\begin{figure}[!htbp]
\centering
\figurefile{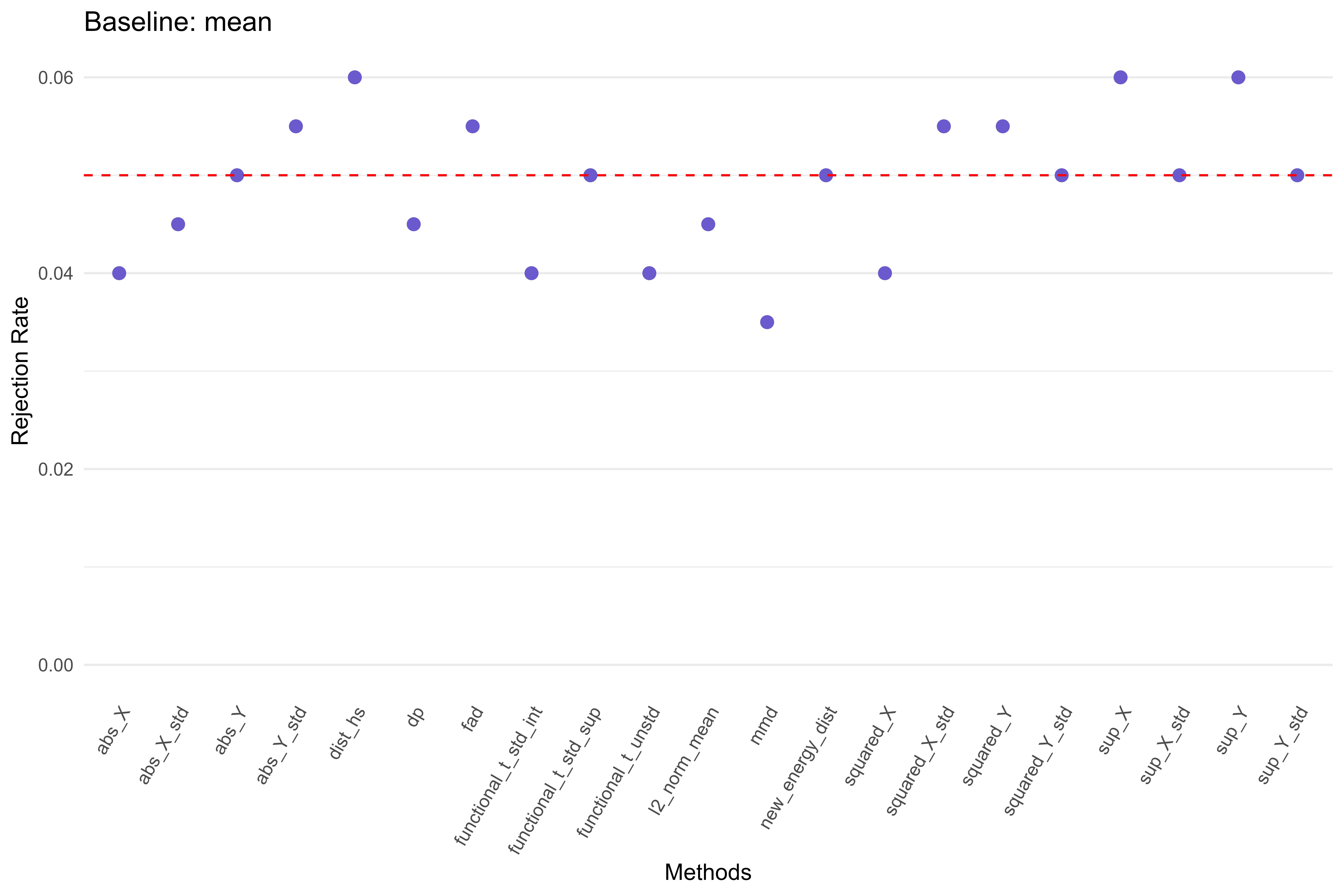}
\caption{Rejection rates under identical distributions for the mean-shift simulations.}
\label{fig:baseline-mean}
\end{figure}

Across the three baselines, the rejection rates range from about
$.035$ to $.075$. Most are near $.05$. Figure~\ref{fig:baseline-mean}
shows the mean-shift baseline, where both groups have the same
mean function and the same Gaussian score distributions.

\begin{figure}[!htbp]
\centering
\figurefile{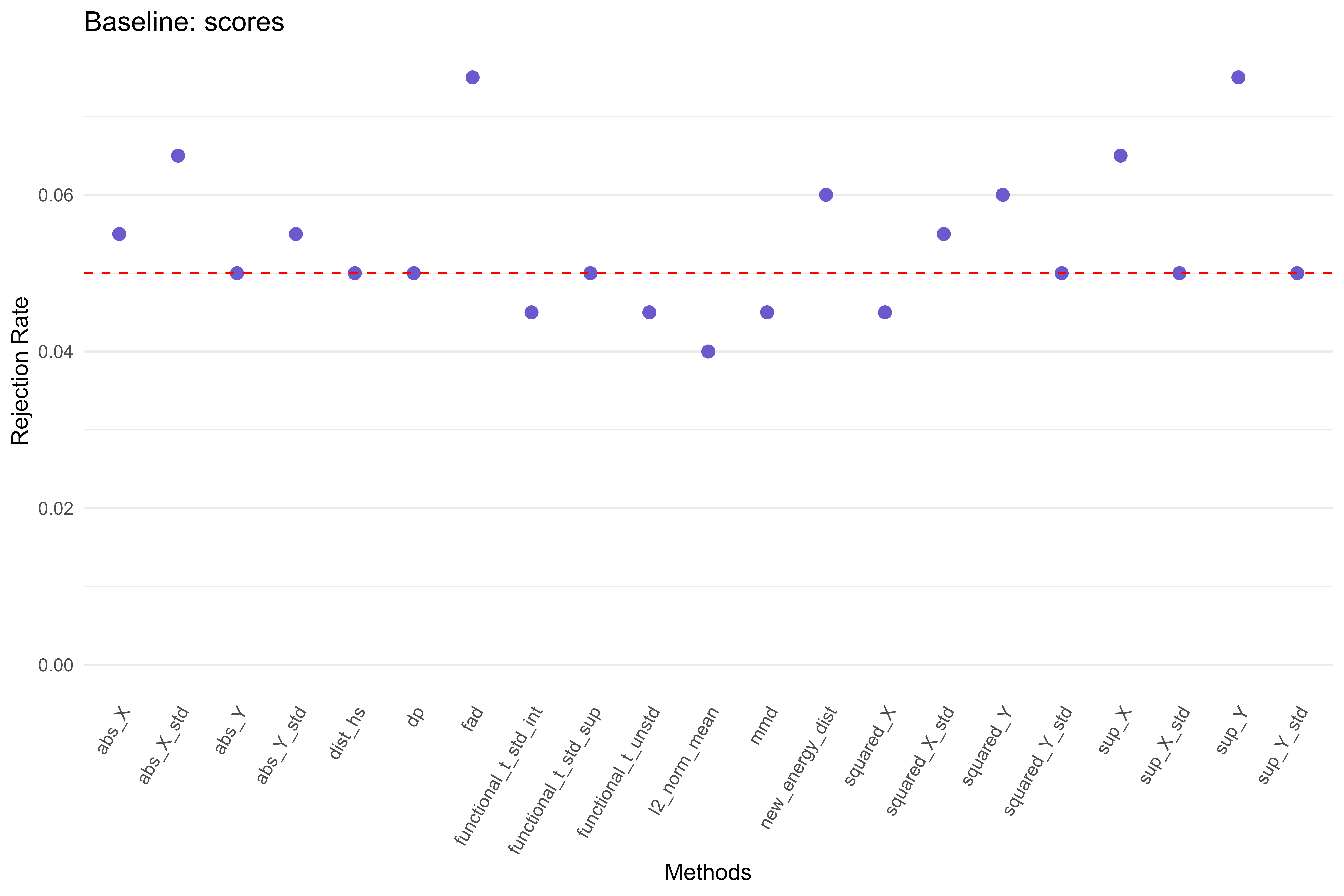}
\caption{Rejection rates under identical distributions for the score simulations.}
\label{fig:baseline-scores}
\end{figure}

Figure~\ref{fig:baseline-scores} shows the score baseline,
including HS, FPCA--AD, and the energy test. Some rejection
rates are above $.05$. Repeated simulations produce sampling
error, so the uncertainty in these estimates needs to be
considered before treating small departures as evidence
of poor calibration.

\begin{figure}[!htbp]
\centering
\figurefile{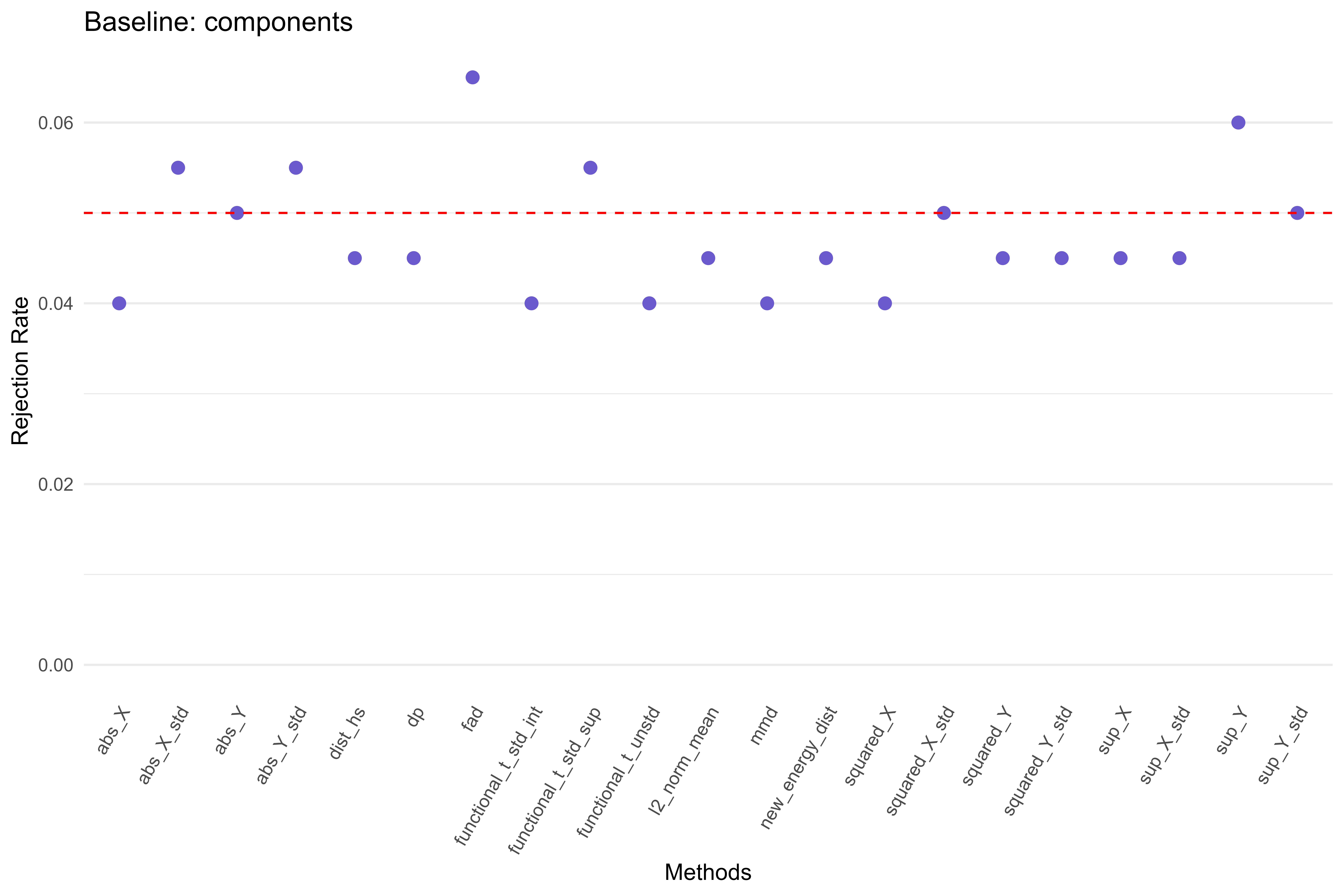}
\caption{Rejection rates under identical distributions for the component simulations.}
\label{fig:baseline-rotation}
\end{figure}

The rotation baseline also has rejection rates close to
$.05$ (Figure~\ref{fig:baseline-rotation}). These null
simulations check the tests under the Gaussian model
used to generate the baseline curves.

\subsection{Score differences with matched means and covariances}

\subsubsection{Heavy-tailed scores}

For each selected component, we replace a Gaussian score
with a scaled Student $t$ score:
\begin{equation}\label{eq:sim-tail}
 \eta_{jk}=\sqrt{\lambda_k}\sqrt{\frac{\nu-2}{\nu}}\,T_{jk},
 \qquad T_{jk}\sim t_\nu,\qquad \nu>2,\quad k\in\mathcal I.
\end{equation}
The scaling gives
$\mathbb E(\eta_{jk})=0$ and
$\operatorname{Var}(\eta_{jk})=\lambda_k$.
The other scores, mean function, and basis functions
follow the baseline model. Because the scores are
independent, the two groups also have the same covariance
function. The difference is in the shape of the score
distributions. Smaller values of $\nu$ give heavier tails,
with more extreme scores. We compare $\nu=3,4,5$.

\begin{figure}[!htbp]
\centering
\figurefile{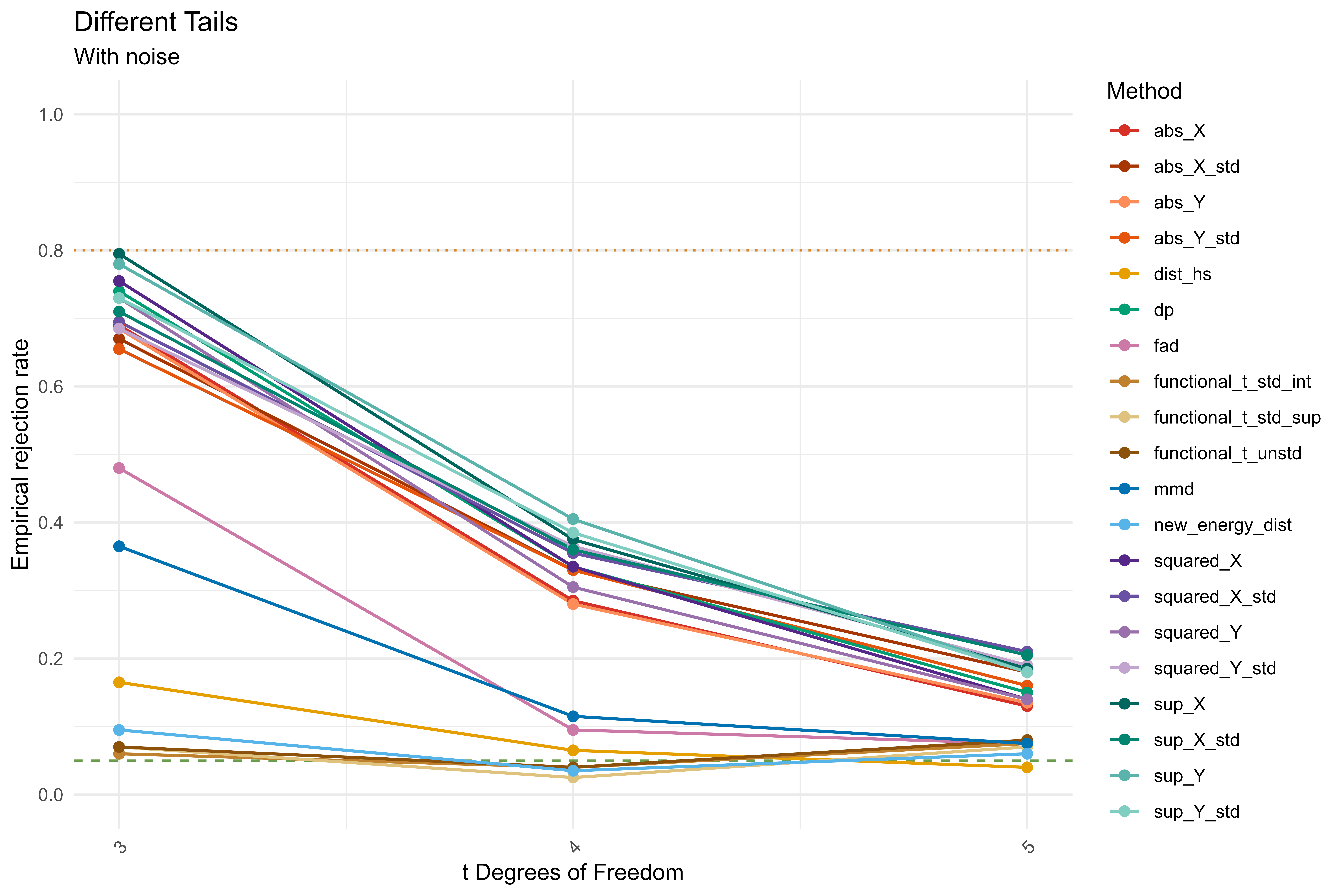}
\caption{Empirical rejection rates for variance-matched Student $t$ scores.}
\label{fig:tails}
\end{figure}

At $\nu=3$, DP rejects in about $65$--$80\%$ of simulations,
compared with $48\%$ for FPCA--AD and $36\%$ for Gaussian
MMD (Figure~\ref{fig:tails}). At $\nu=4$, the DP rates
fall to about $.28$--$.41$. At $\nu=5$, they are about
$.13$--$.21$. The advantage over the other distribution
tests is largest at $\nu=3$.

As $\nu$ increases, the $t$ scores become more like the
Gaussian scores in the first group. All distribution
tests then have less power. The DP methods have higher
power than FPCA--AD, MMD, and the energy test at each
of the three values shown. Since the variances are
matched, their advantage in this example comes from
detecting a difference beyond the mean and covariance.

The mean tests reject infrequently because the population
means agree. The covariance functions also agree. HS is included here
to show how a covariance test behaves when the score
distributions change while their first two moments agree. The DP variants perform
similarly to one another. The small gaps between them
are much less pronounced than their gaps from MMD at
$\nu=3$.

\subsubsection{Bimodal scores}

For each selected component, we draw from a mixture
of two Gaussian distributions:
\begin{equation}\label{eq:sim-mixture}
 W_{jk}\sim\tfrac12 N(-a,1-a^2)+\tfrac12 N(a,1-a^2),
 \qquad \eta_{jk}=\sqrt{\lambda_k}\,W_{jk},
 \qquad 0\le a<1.
\end{equation}
Each score comes from either mixture component with
probability $1/2$. The component means are $-a$ and $a$,
and their common variance
is $1-a^2$. The mixture therefore has mean zero and
variance $(1-a^2)+a^2=1$. It is standard Gaussian
at $a=0$ and has two modes when $a>1/\sqrt2$.
Scaling by $\sqrt{\lambda_k}$ and keeping the scores
independent preserves the mean and covariance functions
of the curves.

The fourth moment shows one difference that remains
after matching the mean and variance:
\[
 \mathbb E(\eta_{jk}^4)=\lambda_k^2(3-2a^4),
\]
whereas the baseline Gaussian score has fourth moment
$3\lambda_k^2$. In the plotted alternative, scores
are more likely to lie around the two mixture centers.

\begin{figure}[!htbp]
\centering
\figurefile{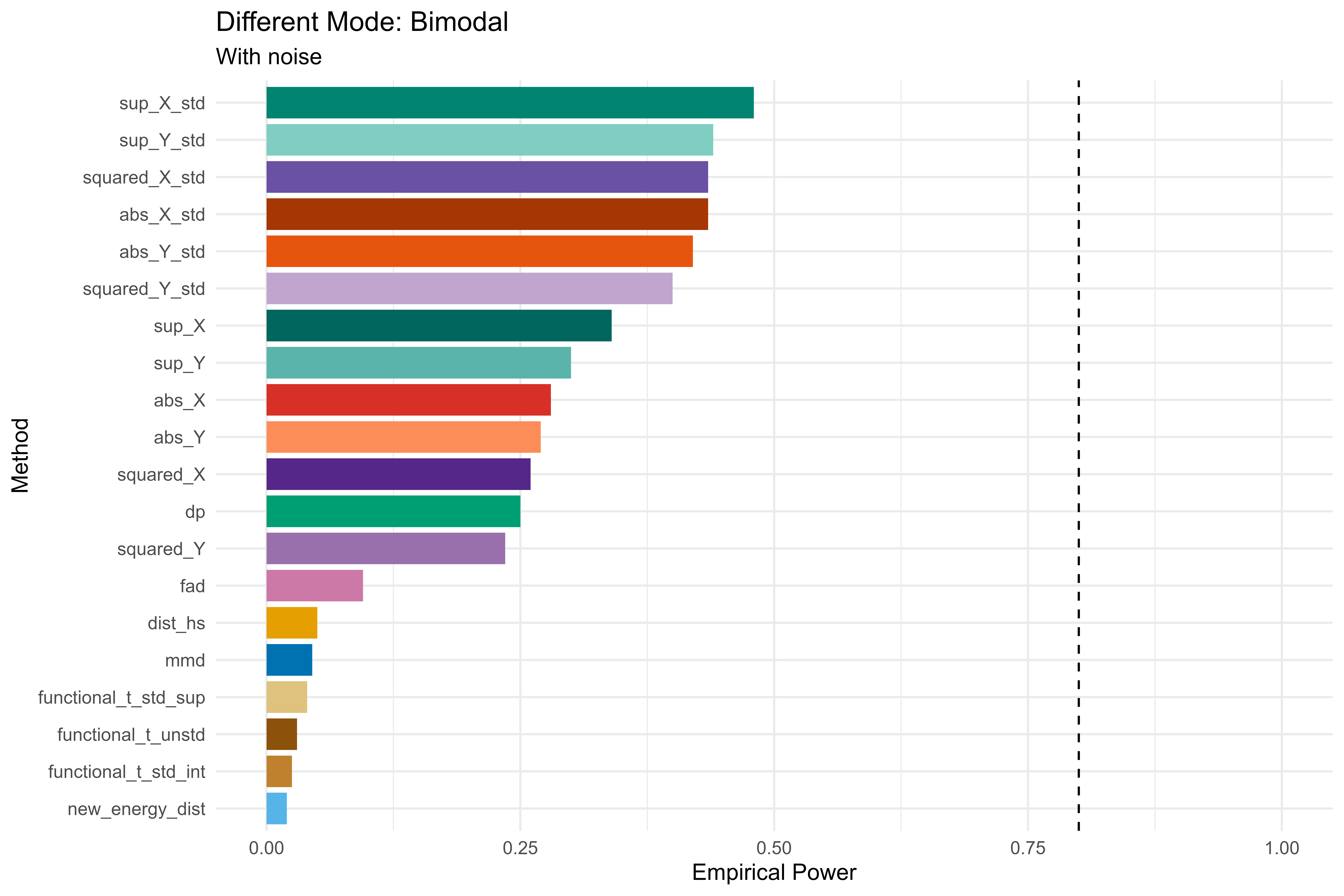}
\caption{Empirical rejection rates for variance-matched bimodal scores.}
\label{fig:bimodal}
\end{figure}

The standardized DP tests reject in about $40$--$48\%$
of simulations, compared with about $25\%$ for the
original DP test (Figure~\ref{fig:bimodal}). In each
pair with the same reference group and radius summary,
the standardized test has higher power.
The highest rate is about $.48$ for \texttt{sup\_X\_std}.
FPCA--AD is around $.10$. MMD and the energy test
reject less often.

Standardization improves every DP variant when the
reference group and radius summary are held fixed.
This is the clearest result for differences within
the DP family in these figures. It also shows that
a DP test can detect two groups with the same mean
and covariance.

Standardization divides each profile difference by
its estimated standard deviation. A difference
therefore receives more weight when that estimate
is small. The maximum version takes the largest
of these standardized differences over radii for
each reference curve. These changes improve power
in this mixture example. The plot alone does not
identify which radii account for the gain. Only one
mixture setting is shown, so the size of the
improvement still needs to be checked at other
mixture separations and sample sizes.

\subsubsection{Skewed scores}

To generate skewed scores, let $U_{jk}$ and $V_{jk}$
be independent standard Gaussian variables and set
\[
 \delta=\frac{\alpha}{\sqrt{1+\alpha^2}},\qquad
 W_{jk}=\delta|U_{jk}|+\sqrt{1-\delta^2}\,V_{jk}.
\]
We subtract the mean and divide by the standard
deviation of $W_{jk}$, then multiply by
$\sqrt{\lambda_k}$:
\begin{equation}\label{eq:sim-skew}
 \eta_{jk}=\sqrt{\lambda_k}
 \frac{W_{jk}-\delta\sqrt{2/\pi}}{\sqrt{1-2\delta^2/\pi}},
 \qquad k\in\mathcal I.
\end{equation}
The resulting scores have mean zero and variance
$\lambda_k$. At $\alpha=0$ they are Gaussian.
We vary $\alpha$ from zero to one. This produces
only mild skewness. The score skewness is
\[
 \gamma_1(\alpha)=
 \frac{4-\pi}{2}
 \frac{\{\delta\sqrt{2/\pi}\}^3}{(1-2\delta^2/\pi)^{3/2}},
\]
which is approximately $.137$ at $\alpha=1$.

\begin{figure}[!htbp]
\centering
\figurefile{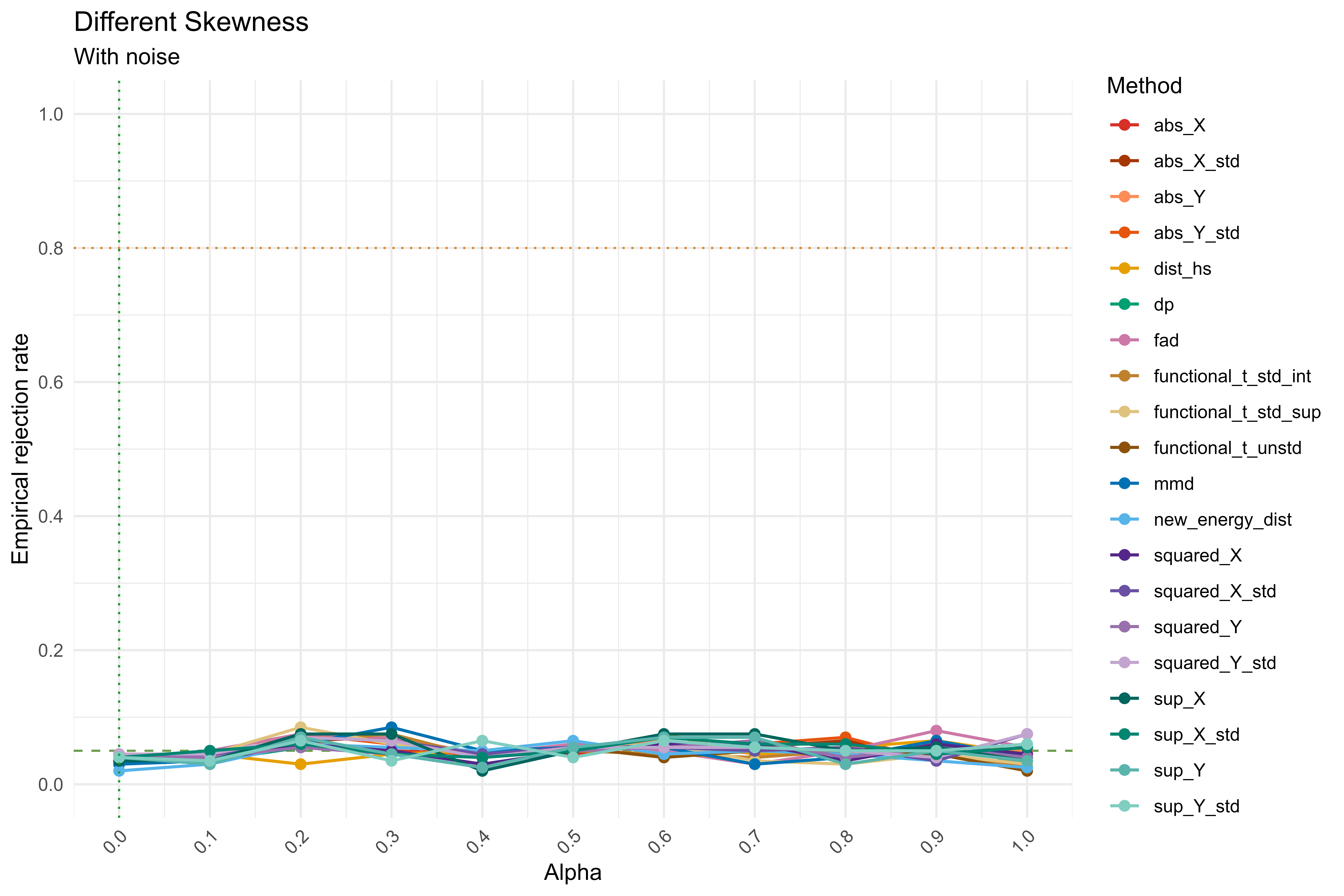}
\caption{Empirical rejection rates for centered, variance-matched skew-normal scores.}
\label{fig:skewness}
\end{figure}

All rejection rates stay near $.05$ as $\alpha$ increases
from zero to one (Figure~\ref{fig:skewness}). The curves
fluctuate without a clear upward trend. Standardizing
the DP differences gives little improvement over this range.

The low power is consistent with the small amount
of skewness introduced over this range. The
groups have matching means and variances, and
their remaining shape difference is difficult
for these tests to detect at the sample sizes
studied. DP performs well for the heavy-tail
and mixture examples, but shows little advantage
for these mild skew-normal changes. 

\subsection{Differences in score variances and correlations}

\subsubsection{Different score variances}

We keep the scores Gaussian and multiply the
variances of selected components by $r$:
\[
 \eta_{jk}\sim N(0,r\lambda_k),\quad k\in\mathcal I,
 \qquad \eta_{jk}\sim N(0,\lambda_k),\quad k\notin\mathcal I.
\]
The means and basis functions agree between groups,
but the covariance functions differ by
\begin{equation}\label{eq:sim-var}
 C_Y(s,t)-C_X(s,t)
     =(r-1)\sum_{k\in\mathcal I}\lambda_k\phi_k(s)\phi_k(t).
\end{equation}
Since the basis functions are orthonormal,
\[
 \|C_Y-C_X\|_{\mathrm{HS}}^2
       =(r-1)^2\sum_{k\in\mathcal I}\lambda_k^2.
\]
The groups have the same distribution at $r=1$.
We use ratios from $.70$ to $1.30$, covering
both smaller and larger variances in group $Y$.

\begin{figure}[!htbp]
\centering
\figurefile{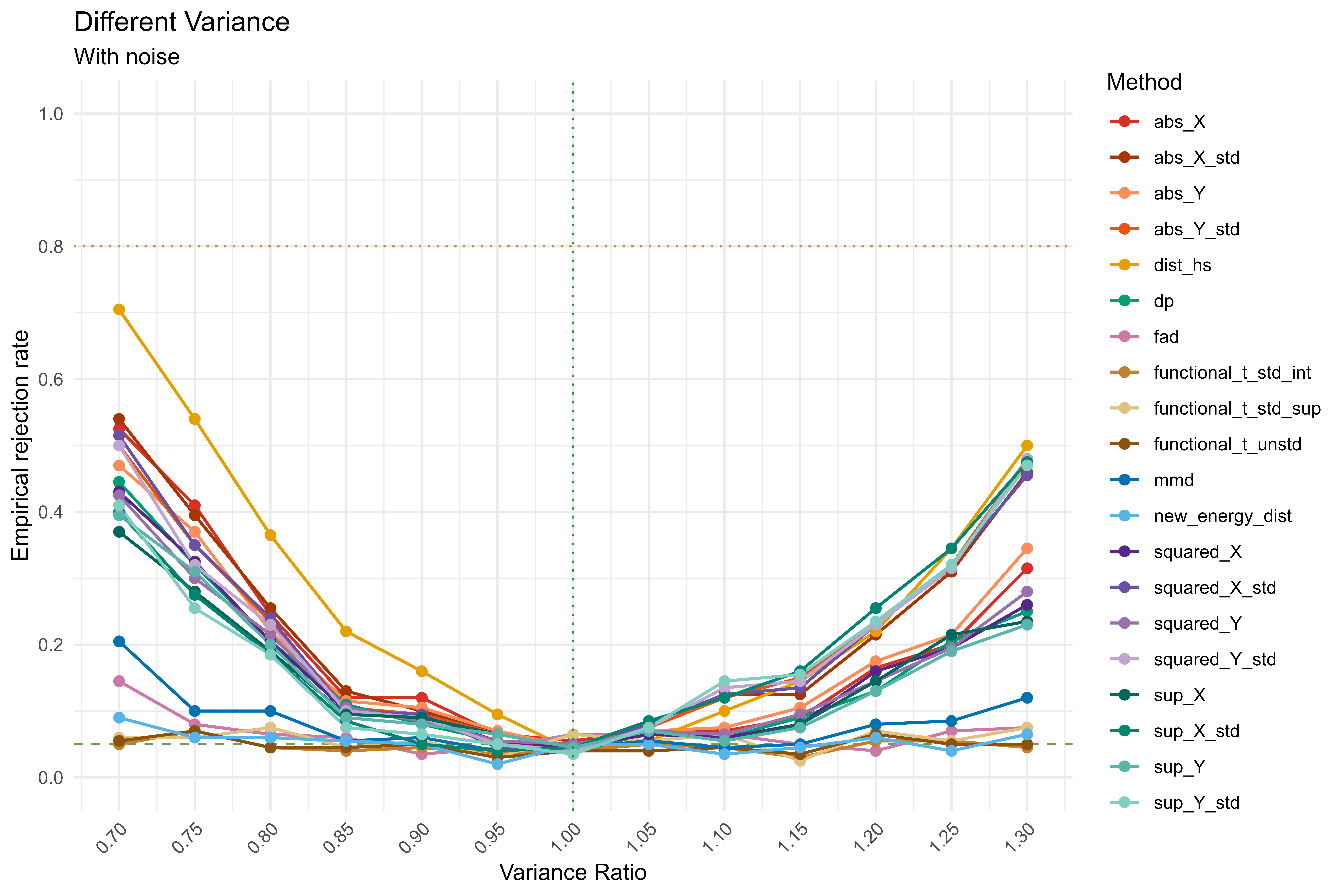}
\caption{Empirical rejection rates as the Gaussian score variance ratio changes.}
\label{fig:variance}
\end{figure}

At $r=.70$, HS rejects in about $70\%$ of simulations.
Several DP variants reject in about $38$--$54\%$, and
Gaussian MMD rejects in about $12\%$
(Figure~\ref{fig:variance}). Rates approach $.05$
near $r=1$ and rise again above one. At $r=1.30$,
HS is around $.50$, with several DP variants
close behind.

HS directly measures the covariance difference
created in this scenario. Its power increases
as $r$ moves away from one. Several DP variants
also detect the change well, since a change in
score variance changes how far curves lie from
each other. Both approaches have substantially
higher power than Gaussian MMD at the ends
of the plotted range.

The curves rise more quickly when variance
decreases than when it increases by the same
amount. For example, $r=.70$ and $r=1.30$ give
the same squared population HS difference.
The variability of the sample covariance
estimates still differs between these settings.
Power therefore depends on more than the size
of the population covariance difference.
Among the DP tests, the variant with the highest power
changes across the ratios shown.

\subsubsection{Unchanged score marginals with changed dependence}

We keep every score marginal Gaussian with
variance $\lambda_k$ and introduce correlations
between scores:
\begin{equation}\label{eq:sim-dependence}
 \boldsymbol\eta_j\sim
 N_K\{0,\Lambda^{1/2}R(r)\Lambda^{1/2}\},
 \qquad \operatorname{diag}\{R(r)\}=\boldsymbol1.
\end{equation}
The covariance functions then differ by
\[
 C_Y(s,t)-C_X(s,t)
   =\sum_{k\ne\ell}\sqrt{\lambda_k\lambda_\ell}
       R_{k\ell}(r)\phi_k(s)\phi_\ell(t).
\]
If only scores $a$ and $b$ have correlation $r$,
this difference is
$r\sqrt{\lambda_a\lambda_b}
 \{\phi_a(s)\phi_b(t)+\phi_b(s)\phi_a(t)\}$.
Thus each score can have the same marginal
distribution in both groups while the curve
covariance functions differ. The figure shows
the correlation setting $r=.7$.

\begin{figure}[!htbp]
\centering
\figurefile{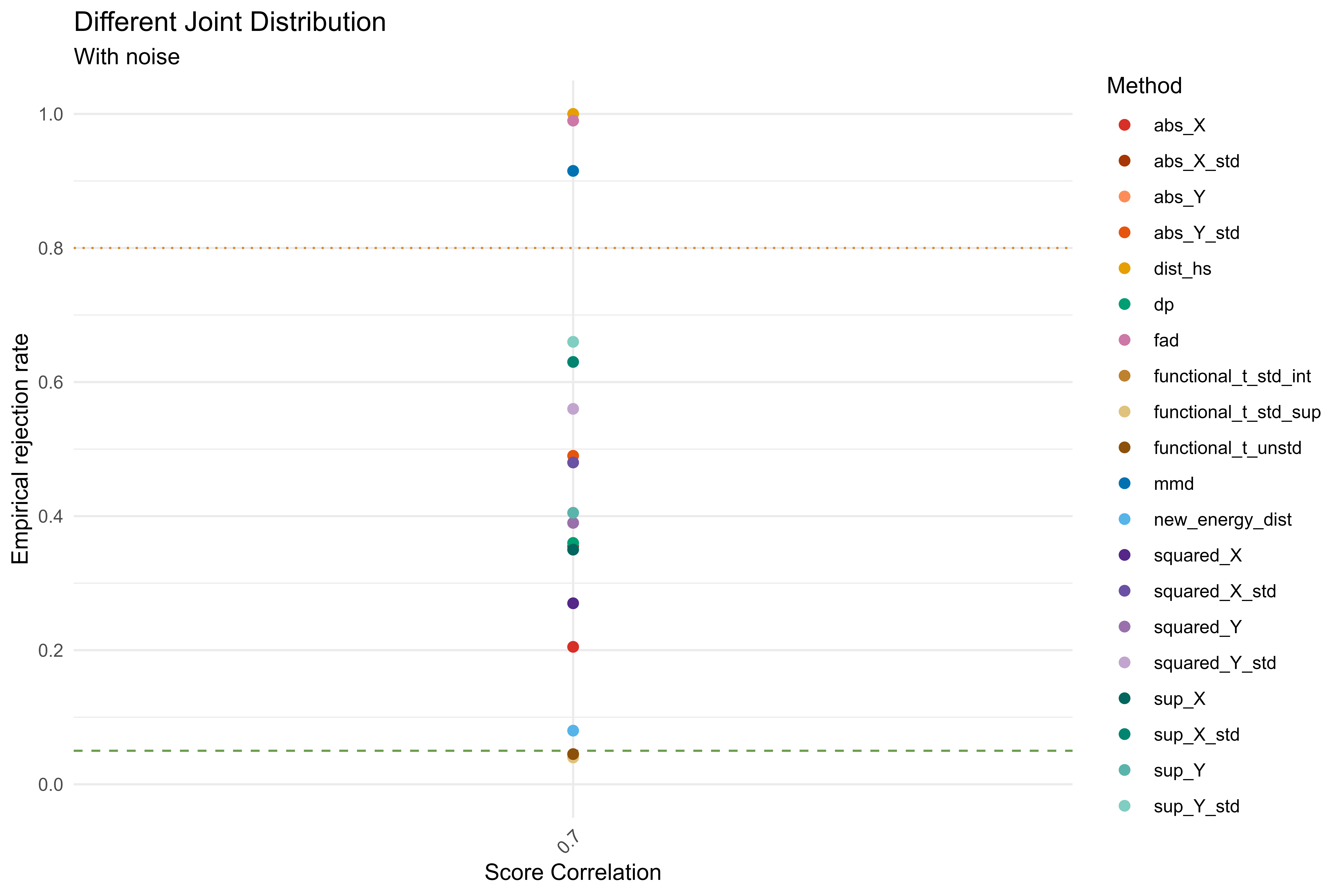}
\caption{Empirical rejection rates at a score correlation of .7 with unchanged Gaussian score marginals.}
\label{fig:dependence}
\end{figure}

At $r=.7$, HS and FPCA--AD reject in nearly every
simulation, and Gaussian MMD rejects in about $92\%$
(Figure~\ref{fig:dependence}). The DP rates range
from roughly $.20$ to $.65$, with the original
DP test around $.35$. The mean tests remain
near $.05$.

HS detects this change through the covariance
function. MMD also has high power. DP rejects
more often than the mean tests, but much less
often than HS, FPCA--AD, or MMD at this setting.

FPCA--AD has high power even though the original
score marginals agree. It tests scores along
the pooled estimated principal directions,
which can combine several original scores.
A linear combination of correlated scores
can have a different variance from the same
combination of independent scores. In a
direction with coefficient vector $v$, that
variance difference is
\[
 v^{\mathsf T}\Lambda^{1/2}\{R(r)-I\}\Lambda^{1/2}v.
\]
It can be nonzero even when the original
marginal variances agree. This gives FPCA--AD
a difference to detect along the pooled
directions. The figure compares the tests
at one correlation value.

\subsection{Scores with infinite variance}

For the selected components, we use Student
$t$ scores with $1<\nu_\infty\le2$. Their means
exist and equal zero, and their variances are
infinite. We match the interquartile ranges
to the Gaussian baseline:
\begin{equation}\label{eq:sim-infinite}
 \eta_{jk}=\sqrt{\lambda_k}\,
       \frac{q_N(.75)}{q_{\nu_\infty}(.75)}\,T_{jk},
 \qquad T_{jk}\sim t_{\nu_\infty}.
\end{equation}
Here $q_N$ and $q_{\nu_\infty}$ are the standard
Gaussian and Student $t$ quantile functions.
By symmetry,
\[
 \operatorname{IQR}(\eta_{jk})
    =2\sqrt{\lambda_k}\,q_N(.75).
\]
The central half of the scores therefore has
the same spread in both groups, while the
$t$ scores have much heavier tails.

Each generated curve has a finite $L^2$ norm
almost surely because the expansion has
finitely many components. Its expected
squared norm is infinite. This extends the
tail comparison to a case where the groups
have no finite covariance functions to match.

\begin{figure}[!htbp]
\centering
\figurefile{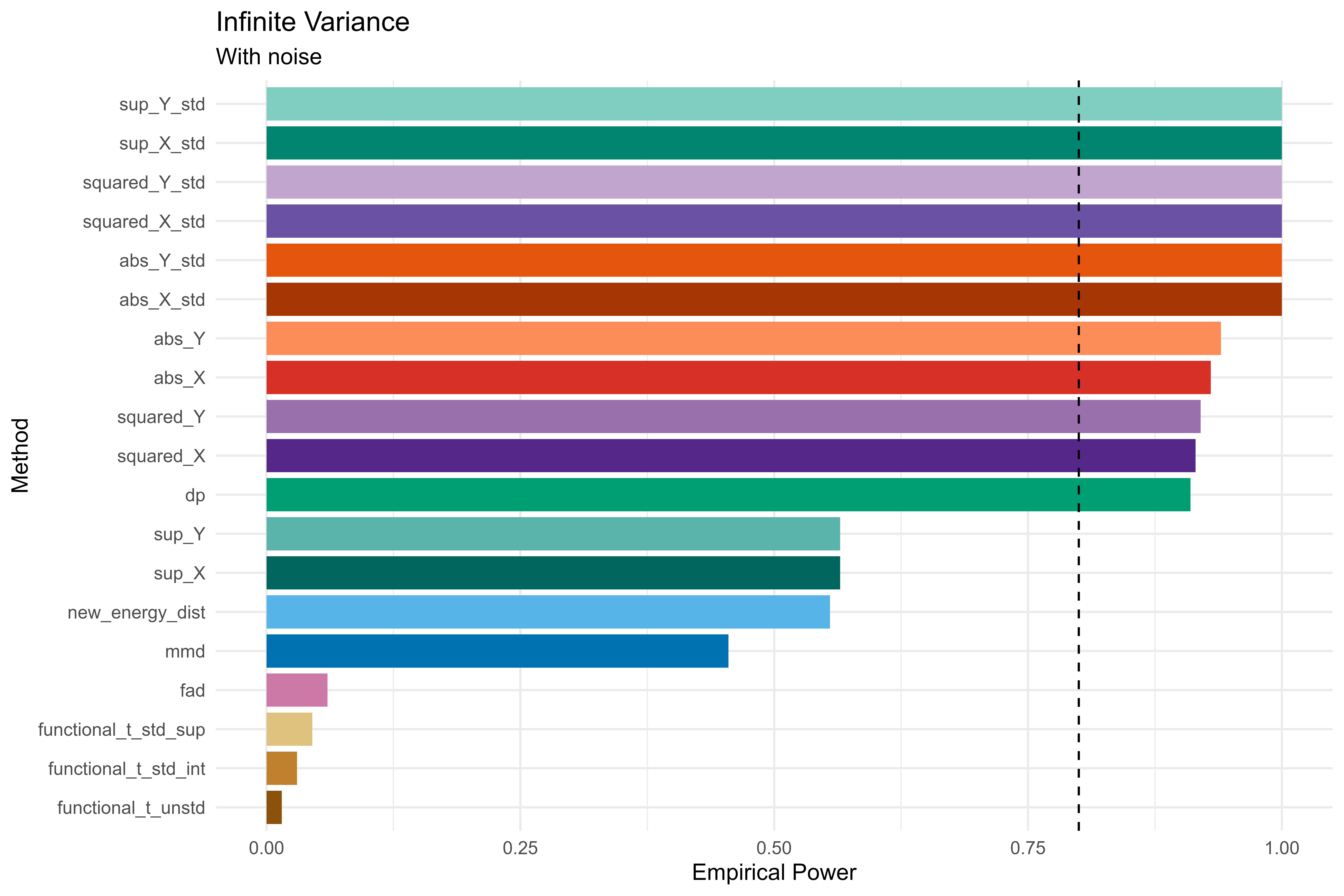}
\caption{Empirical rejection rates for the infinite-variance score alternative.}
\label{fig:infinite}
\end{figure}

All six standardized DP tests reject in essentially
every simulation (Figure~\ref{fig:infinite}).
The original DP test is around $.91$.
The unstandardized squared and absolute tests
are around $.91$--$.94$, while the unstandardized
maximum tests are about $.56$. The energy test
is also about $.56$, Gaussian MMD is about
$.46$, and FPCA--AD has much lower power.

The strong results for DP show that it detects
this large tail difference well. The radius
summary also matters. The unstandardized
integrated statistics reject much more often
than the unstandardized maxima. An integral
adds differences over many radii, whereas
a maximum uses the largest difference.
All standardized summaries have rates close
to one in this example.

The energy test remains applicable because
its kernel is bounded. Its lower power here
describes the performance of the particular
reference kernel used in the comparison.
HS is omitted because the modified curves
have no finite covariance operator.

\subsection{Mean-function differences}

For these scenarios, the groups have the same
Gaussian score distribution and the same
basis. Let
$\sigma_{\mathrm{within}}^2=\sum_{k=1}^K\lambda_k$.
We generate the second group as
\[
 Y_j(t)=\mu(t)+c\,\sigma_{\mathrm{within}}g(t)
                    +\sum_{k=1}^K\eta_{jk}\phi_k(t),
 \qquad \eta_{jk}\sim N(0,\lambda_k).
\]
The mean difference is
$c\,\sigma_{\mathrm{within}}g(t)$, and the
covariance functions agree. We increase $c$
from zero to $.50$.

\subsubsection{Constant global shift}

We set $g(t)=1$, so the mean shifts by the
same amount at every time point:
\[
 \mu_Y(t)-\mu_X(t)=c\,\sigma_{\mathrm{within}},
 \qquad
 \|\mu_Y-\mu_X\|_{L^2}^2=c^2\sum_{k=1}^K\lambda_k.
\]
Each Fourier component used to generate
the curves has integral zero. Averaging
a latent curve over the domain therefore
removes its random score contribution
and retains the constant mean shift.

\begin{figure}[!htbp]
\centering
\figurefile{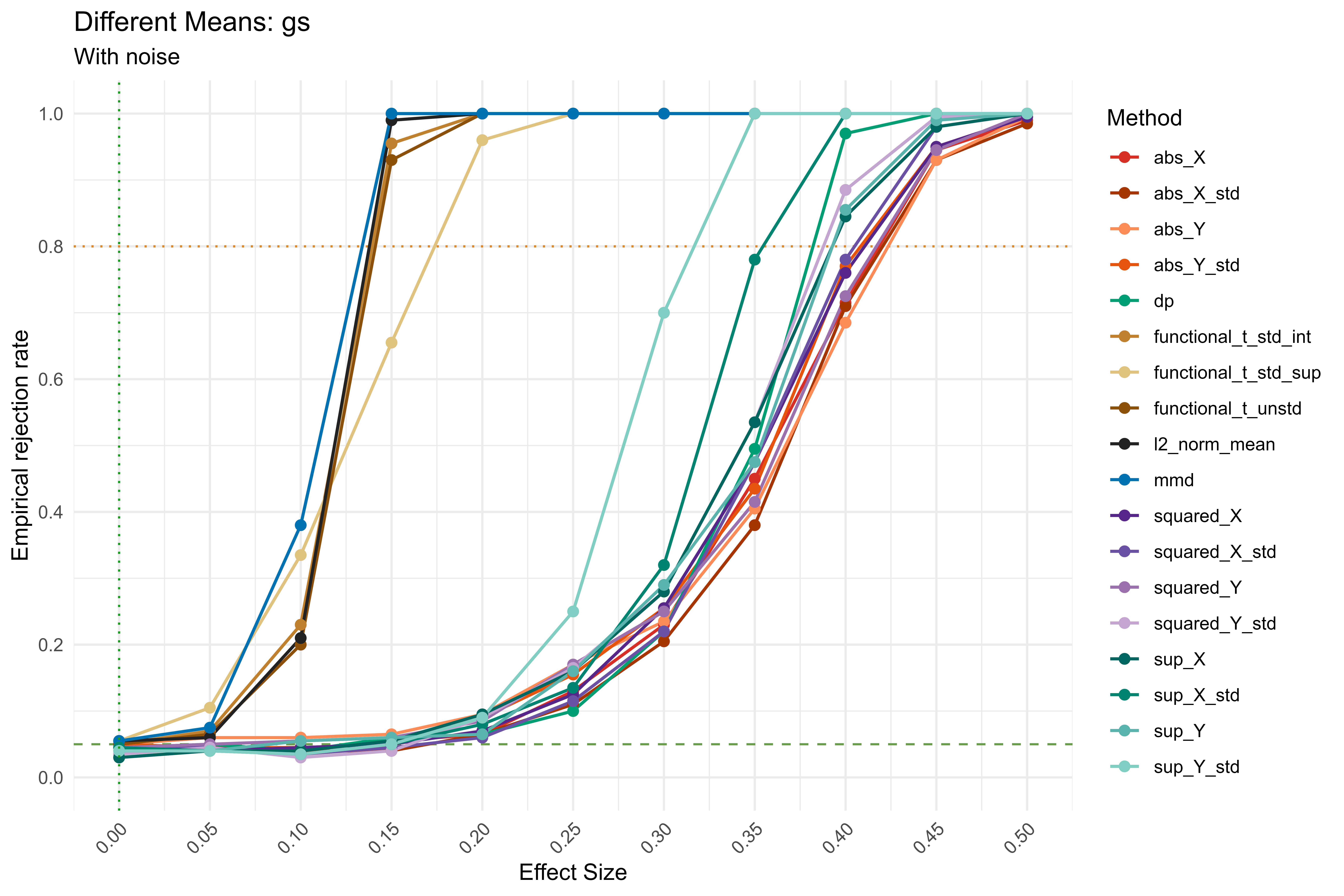}
\caption{Empirical rejection rates for a constant global mean shift.}
\label{fig:mean-constant}
\end{figure}

Gaussian MMD and several mean tests
reach rates close to one at $c=.15$--$.20$
(Figure~\ref{fig:mean-constant}). Most DP tests
need larger shifts, with several reaching
similar rates near $c=.45$--$.50$.
The standardized maximum test using $Y$
references gains power earlier than most
of the other DP tests.

A shift in the same direction at every time
point is well suited to a mean comparison.
The constant direction also has no latent
variation under the Fourier model used here.
Measurement noise adds variation to the
observed curves, but averaging over time
can still make the shift easy to detect.

DP uses distances between whole curves,
which include variation along all the
generating components. In this example,
the mean tests and MMD detect the shift
at much smaller values of $c$. The gap
shows that DP's advantage for some score
changes does not carry over to every
type of group difference.

\subsubsection{Nonconstant global shift}

We use a fixed nonconstant function
$g_{\mathrm{nc}}$ that is not proportional
to any single component:
\[
 \mu_Y(t)-\mu_X(t)=c\,\sigma_{\mathrm{within}}g_{\mathrm{nc}}(t),
 \qquad
 g_{\mathrm{nc}}\ne b\phi_k
 \quad\text{for all }b\in\mathbb R,\ k=1,\ldots,K.
\]
The generator takes the values of
$g_{\mathrm{nc}}$ on the observation grid.
The squared mean difference is
\[
 \|\mu_Y-\mu_X\|_{L^2}^2
   =c^2\sigma_{\mathrm{within}}^2\|g_{\mathrm{nc}}\|_{L^2}^2.
\]
Thus both $c$ and the norm of the supplied
function determine the size of the shift.
The function may have nonzero projections
onto the baseline components.

\begin{figure}[!htbp]
\centering
\figurefile{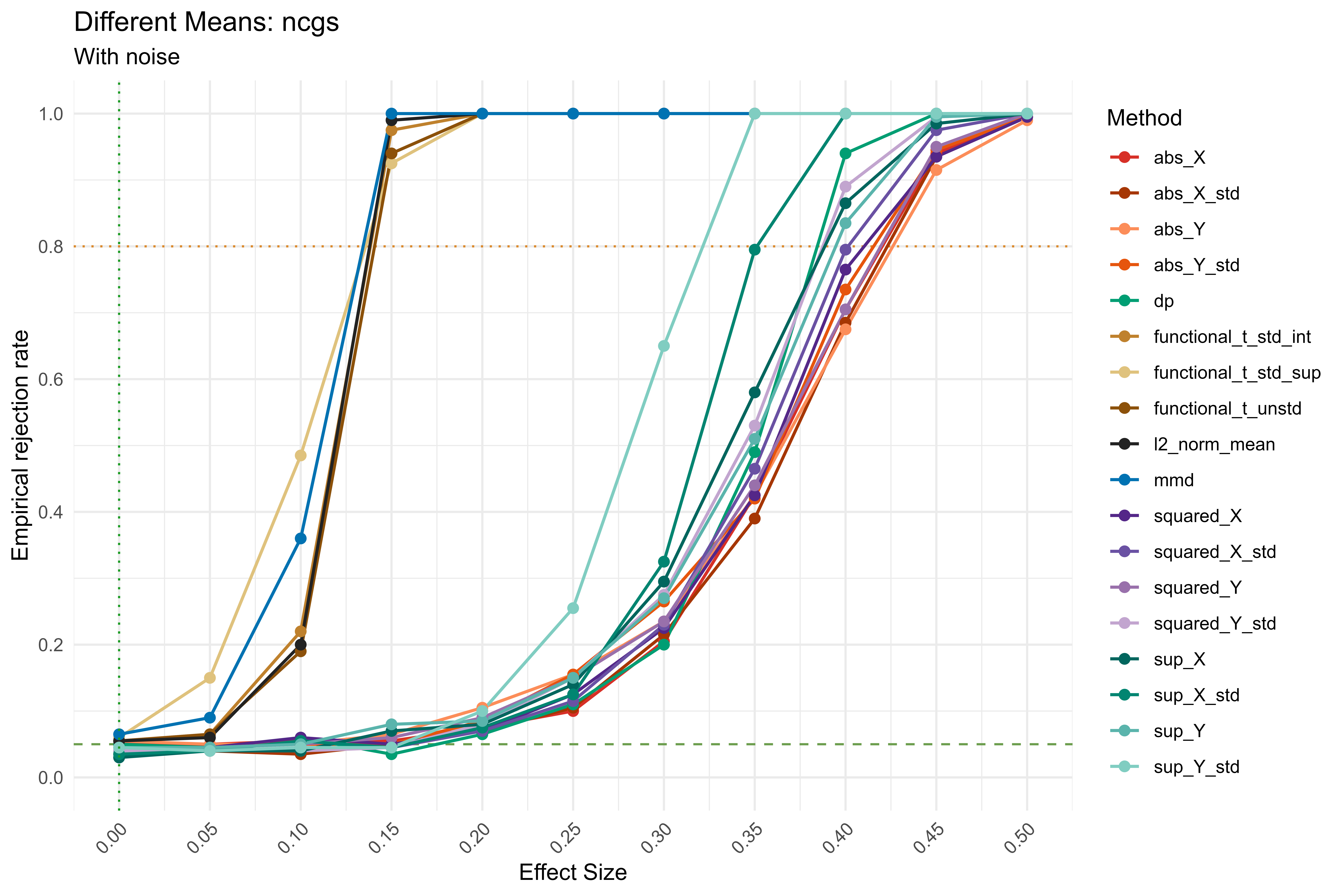}
\caption{Empirical rejection rates for a nonconstant global mean shift.}
\label{fig:mean-nonconstant}
\end{figure}

Several mean tests and Gaussian MMD
again reach rates close to one at
$c=.15$--$.20$ (Figure~\ref{fig:mean-nonconstant}).
Most DP tests have low power at these values
and improve at larger shifts.
Among the DP tests, the standardized maximum
test using $Y$ references has one of the
earliest increases in power.

The mean tests also perform well when the
mean difference varies over time. How
well an integrated or maximum statistic
performs depends on where the mean
difference is largest and how variable
the curves are at those times.

The generator uses $g_{\mathrm{nc}}$ as
supplied, without normalizing its norm.
The same value of $c$ can therefore give
a different overall mean difference
from the constant-shift scenario.
Within this scenario, all tests use
the same simulated curves.

\subsubsection{Shift along the first component}

We set $g(t)=\phi_1(t)$, giving
\[
 \mu_Y(t)-\mu_X(t)=c\,\sigma_{\mathrm{within}}\phi_1(t),
 \qquad
 \|\mu_Y-\mu_X\|_{L^2}^2=c^2\sigma_{\mathrm{within}}^2.
\]
This shifts the mean of the first score
by $c\,\sigma_{\mathrm{within}}$ while
keeping its variance at $\lambda_1$.
The other scores follow the same
distributions in both groups.
The shift, divided by the first score's
standard deviation, is
$c\sqrt{\sum_k\lambda_k/\lambda_1}$.

\begin{figure}[!htbp]
\centering
\figurefile{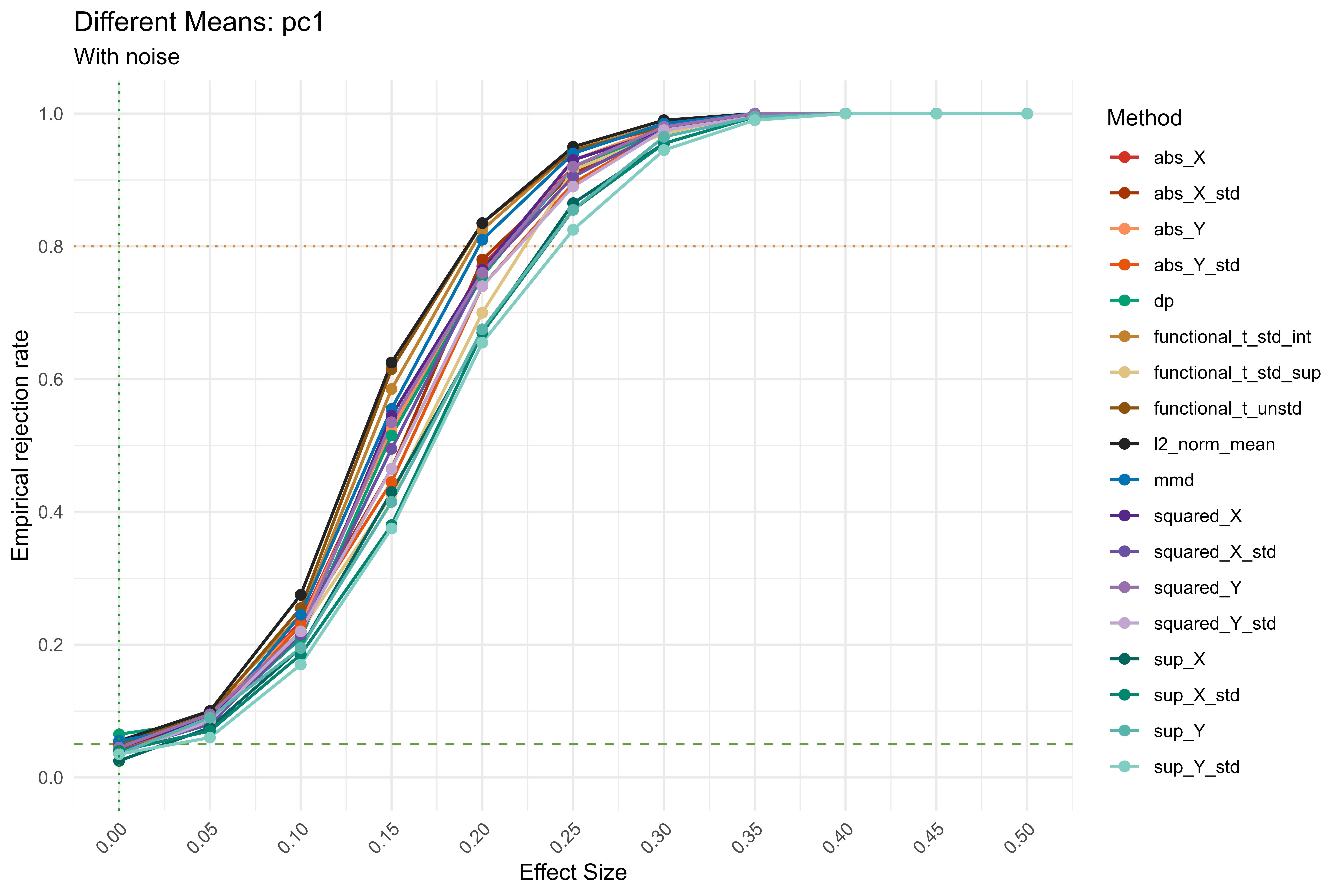}
\caption{Empirical rejection rates for a mean shift along the first component.}
\label{fig:mean-pc1}
\end{figure}

The methods have more similar power in this
setting (Figure~\ref{fig:mean-pc1}). At
$c=.20$, their rejection rates are about
$.70$--$.83$. Nearly all approach one
by $c=.35$. The mean tests generally
have higher power at intermediate values
of $c$, but their advantage over DP
is smaller than for the global shifts.

At the same value of $c$, this shift
has the same $L^2$ norm as the constant
shift. It follows a direction in
which the baseline curves already
vary. The mean difference must
therefore be detected against the
existing first-score variation.
This helps explain why equal-sized
mean shifts can have different
power curves.

The smaller gap between DP and the
mean tests shows that the direction
of the mean change affects their
relative performance. The constant
and nonconstant global shifts give
the mean tests a larger advantage
than the first-component shift.

\subsection{Rotation of component functions}

We rotate the first two basis functions:
\[
 \psi_1=\cos\theta\,\phi_1+\sin\theta\,\phi_2,\qquad
 \psi_2=-\sin\theta\,\phi_1+\cos\theta\,\phi_2,
\]
and keep $\psi_k=\phi_k$ for $k>2$.
The groups share the mean function
and the independent Gaussian score
distributions. In coordinates of
the original basis, the covariance
change for the first two components is
\begin{equation}\label{eq:sim-rotation}
 \Delta\Sigma_{12}=(\lambda_1-\lambda_2)
 \begin{pmatrix}
  -\sin^2\theta & \sin\theta\cos\theta\\
   \sin\theta\cos\theta & \sin^2\theta
 \end{pmatrix}.
\end{equation}
The rotation preserves the eigenvalues
and total integrated variance.
When $\lambda_1\ne\lambda_2$, it
changes the covariance function, with
\[
 \|C_Y-C_X\|_{\mathrm{HS}}^2
      =2(\lambda_1-\lambda_2)^2\sin^2\theta.
\]
We use angles of $15^\circ$, $30^\circ$,
and $45^\circ$.

\begin{figure}[!htbp]
\centering
\figurefile{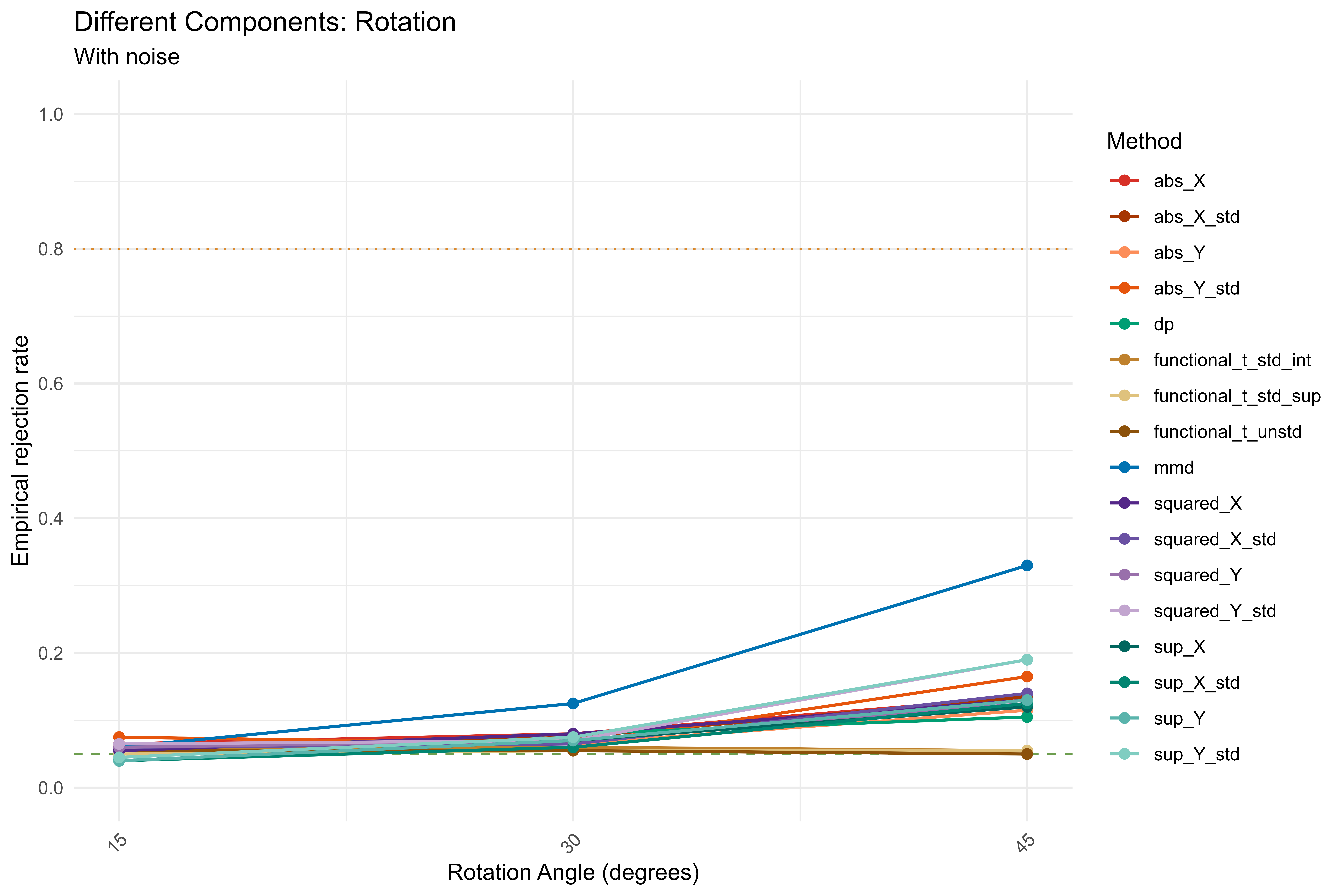}
\caption{Empirical rejection rates as the first two basis functions are rotated.}
\label{fig:rotation}
\end{figure}

All tests have low power at $15^\circ$
(Figure~\ref{fig:rotation}). Gaussian MMD
rises to about $.13$ at $30^\circ$
and $.33$ at $45^\circ$. At $45^\circ$,
the highest DP rate is about $.19$,
with many variants between $.10$ and
$.15$. The mean tests remain near $.05$.

The covariance difference grows with
$\sin^2\theta$, and both MMD and
several DP variants gain power as
the angle increases. The mean
functions agree, which explains
the low rejection rates of the
mean tests.

Rotation changes the directions in
which curves vary while preserving
the amount of variation along
their own principal directions.
For the latent curves, it also
preserves the distribution of
distances between observations
within each group. Distances
between the two groups can still
change, so DP can detect the
rotation. In these simulations,
MMD detects it more often.
The rotation comparison includes
MMD, the mean tests, and DP methods.

\section{Discussion}\label{sec:discussion}

Distance-profile tests had their clearest advantages when the
score distributions differed in tail weight or modality. The
results for skewness and dependence show how much the relative
performance can change across score alternatives.

The bimodal result motivates a closer comparison within the
distance-profile family. A follow-up study could vary the reference
group, the discrepancy summary, and standardization one at a time.
For example, two squared-discrepancy statistics that both use
reference curves from both groups could isolate the effect of
standardization relative to the original test. A wider range of
alternatives and sample sizes would show when differences between
variants persist.

A second direction is to test whether a wavelet representation changes
the relative power of distance-profile tests. A full orthonormal
wavelet transform preserves $L^2$ distances, so it leaves the
distance-profile statistic unchanged up to numerical error when the
same metric is used. Selecting or weighting scales changes the
distance and could help when group differences occur over short
time intervals or at particular scales. Applying the same wavelet
representation to the comparators would let us assess whether
distance-profile tests benefit more.

A third direction is to compare the tests after adjustment for a
covariate that influences curves in both groups. In a simulation,
we could give the covariate the same effect in both groups and
compare the tests before and after adjustment. If the target is
equality of the curve distributions at a given covariate value,
the test and its calibration should reflect that conditional
hypothesis.

\clearpage
\begingroup
\small
\raggedright

\endgroup
\end{document}